\documentclass[letterpaper]{article} 
\usepackage{aaai2027}    
\usepackage[hyphens]{url}            
\usepackage{graphicx}                
\usepackage{natbib}                  
\usepackage{caption}                 
\usepackage{amsmath,amssymb,amsfonts}
\usepackage{booktabs}
\usepackage{multirow}
\usepackage{pifont}

\newif\ifCRreview
\CRreviewtrue
\ifCRreview
  \usepackage{xcolor}
  \definecolor{CRReviewBlue}{RGB}{0,70,180}
\fi

\newcommand{\R}{\mathbb{R}}

\newcommand{\xb}{\mathbf{x}}
\newcommand{\Mb}{\mathbf{M}}
\newcommand{\ec}{\mathbf{e}_c}

\title{Target-Conditioned Spatial Audio Reasoning in Multi-Event Scenes}

\author{
    Yongqiang Chen\textsuperscript{\rm 1}, Peiwei Chang\textsuperscript{\rm 1},
    Yuelan Cheng\textsuperscript{\rm 1}, Yaru Chen\textsuperscript{\rm 1},\\
    Liting Gao\textsuperscript{\rm 1}, Junqi Zhao\textsuperscript{\rm 1},
    Wei Xie\textsuperscript{\rm 2}, Xiatian Zhu\textsuperscript{\rm 1},
    Wenwu Wang\textsuperscript{\rm 1}\corresponding
}
\affiliations{
    \textsuperscript{\rm 1}University of Surrey, Guildford, United Kingdom\\
    \textsuperscript{\rm 2}Guangxi University, Nanning, China\\
    yongqiang.chen@surrey.ac.uk, w.wang@surrey.ac.uk
}

\begin{document}

\maketitle

\begin{abstract}
Large audio-language models (LALMs) have advanced rapidly in semantic audio understanding, but still struggle to reason about the spatial properties of queried sound events under interference, especially in multi-event binaural mixtures. 
Acoustic scenes often contain a variable number of interfering events, making full-scene decomposition difficult. We therefore study target-conditioned spatial audio reasoning, where a model extracts spatial evidence for a specified event while ignoring competing sources. We introduce TC-SpARQ (Target-Conditioned Spatial Audio Reasoning for Questions), a binaural question-answering benchmark covering static and dynamic spatial reasoning, absent-event queries, and held-out interference. We further propose SMOSS-Audio, which augments a LALM with an event-conditioned spatial encoder that combines binaural cues with query and mixture evidence to estimate frame-level activity, azimuth, elevation, and distance. 
Experiments show that SMOSS-Audio achieves higher macro QA accuracy than the evaluated baselines, while ablation and control studies confirm the importance of query conditioning, absent-event training, and audio-spatial evidence.

\end{abstract}

\begin{links}
    \link{Code}{https://github.com/jackykj/TC-SpARQ}
\end{links}

\section{Introduction}

Large audio-language models (LALMs) have improved audio question answering (QA) and general audio understanding~\cite{ltu,qwen2audio,moss-audio,lin2026stepaudio,team2026qwen3}. Most existing systems are designed for semantic audio understanding, such as recognizing what sound events occur, identifying when they occur, or describing the content of an audio clip. 
Spatial reasoning, however, depends on spatial cues such as interaural time differences (ITD) and interaural level differences (ILD) derived from binaural recordings, or direction of arrival (DOA) of sound sources derived from multi-channel recordings, which provide evidence about source direction and motion~\cite{bat,wilkinghoff2026dspast}.
Many LALMs utilize monaural audio encoders or representations that do not explicitly preserve these cues. 
Recent work introduces dedicated spatial encoders for audio-language models~\cite{bat,tang2024can,you2026world,wilkinghoff2026dspast}, but typically overlooks the presence of multiple sound sources within the same acoustic scene, where different sources may occur in distinct positions or follow different motion trajectories. Moreover, many of these methods assume a fixed number of sound sources, which limits their applicability to multi-event acoustic environments where the number of sources can vary over time~\cite{locateThis,text-queried,tqsed}.

In this work, we focus on a practical form of spatial reasoning: target-conditioned spatial audio reasoning in multi-event scenes. Given a binaural mixture that may contain the target event and other interfering events, as well as a text query specifying the target event, the model must answer questions about the spatial state of the queried event. 
Solving such questions requires more than recognizing the event category. The model must bind the text query to the corresponding acoustic source, extract spatial evidence for that source from the binaural mixture while ignoring the competing events, and map that evidence to the requested answer.

To support this setting, we introduce \textbf{TC-SpARQ}
(\textbf{T}arget-\textbf{C}onditioned \textbf{Sp}atial \textbf{A}udio \textbf{R}easoning for \textbf{Q}uestions), a binaural QA benchmark for target-specific spatial reasoning in multi-event scenes. TC-SpARQ contains 12 static and dynamic question types, present- and absent-event queries, and
mixtures with zero, one, or two interferers. A held-out three-interferer split evaluates generalization beyond the interference range observed during training.

We further propose \textbf{SMOSS-Audio}, which augments MOSS-Audio with an event-conditioned spatial encoder. The encoder represents the binaural mixture using spatial cues, and predicts the queried event's frame-level activity, azimuth, elevation, and distance. Its evidence-aware conditioning with feature wise linear modulation (FiLM) combines the target-query embedding, an acoustic summary of the mixture, and their element-wise interaction. This allows the same query to induce different feature transformations depending on the acoustic evidence available in the scene. Present--absent multi-view training further teaches the encoder to switch between queried sources over the same mixture and suppress predictions for unsupported queries. The resulting target-specific spatial representation is injected into the language-model decoder as explicit spatial evidence.

We evaluate SMOSS-Audio against general LALMs, task-tuned audio-language baselines, and spatial-audio reasoning models. SMOSS-Audio achieves the strongest performance among the evaluated LALMs across all 12 Test types and remains effective on the held-out three-interferer split. Choice permutation, zero audio, and zero spatial controls further distinguish genuine audio-spatial evidence use from answer-position and language priors.

Our contributions are:
\begin{itemize}
    \item We introduce \textbf{TC-SpARQ}, a binaural QA benchmark for target-specific spatial reasoning in multi-event scenes, covering static and dynamic tasks, absent-event queries, and held-out three-interferer generalization.
    \item We propose \textbf{SMOSS-Audio}, an enhanced LALM that injects event-conditioned localization and tracking evidence into MOSS-Audio through spatial tokens.
    \item We develop a prior-aware evaluation protocol with choice-permutation, zero-audio, and zero-spatial controls to analyze answer-position priors, language priors, and target-conditioned spatial evidence.
\end{itemize}

\section{Related Work}

\paragraph{Large audio-language models.}
LALMs connect pretrained acoustic encoders
with language models for audio classification, captioning, and question answering~\cite{ltu,salmonn,qwen2audio,dinkel2025midashenglm,moss-audio}.
Representative systems such as Qwen2-Audio~\cite{qwen2audio}, MiDashengLM~\cite{dinkel2025midashenglm}, and MOSS-Audio~\cite{moss-audio}
support broad understanding of speech, environmental sounds, and music.
However, they primarily model semantic or global acoustic content and are
not explicitly designed to extract target-specific spatial evidence from
binaural mixtures.

\paragraph{Spatial audio reasoning.}
Spatial-audio benchmarks show that existing LALMs remain limited in localization, motion understanding, and spatially grounded
reasoning~\cite{starbench,sonicbench}.
Spatial encoders and spatial audio-language systems address these limitations by modeling binaural or multichannel cues and connecting them
to language models~\cite{bast,wilkinghoff2026dspast,bat,owl,phasecoder,sci-phi}.
BAT~\cite{bat} and OWL~\cite{owl} focus on spatial question answering, while PhaseCoder~\cite{phasecoder} and Sci-Phi~\cite{sci-phi} model structured spatial properties of multichannel acoustic scenes.
SPUR, ST-AudioLM, and Spatial-Omni exploit first-order Ambisonics (FOA) for spatial audio-language modeling~\cite{spur,cr_staudio2026,zhu2026spatialOmni}. Movement-centric stereo QA has also been studied~\cite{cr_sridhar2026dynamic}.
Most existing settings emphasize scene-level or all-source spatial understanding rather than reasoning about a queried event in multi-event scenes.

\paragraph{Target-conditioned localization.}
Sound event localization and detection (SELD) jointly estimates sound-event activity and direction, typically over a fixed class vocabulary~\cite{seld,politis2021seld}.
Class- and text-conditioned methods improve flexibility by localizing only a specified event: Locate-This uses a class-conditioned  activity-coupled Cartesian DOA (ACCDOA)
representation~\cite{locateThis,shimada2021accdoa}, text-queried localization accepts natural-language target descriptions~\cite{text-queried},
and zero- or few-shot SELD supports classes specified after training~\cite{shimada2024zero}.
Our work extends this target-conditioning principle from localization to spatial QA over direction, distance, elevation, and motion in interfering binaural mixtures.

\section{Method}
In this section, we first formalize the task, then introduce the event-conditioned spatial encoder, its integration with MOSS-Audio, and the multi-view training strategy.

\begin{figure}[t]
    \centering
    \includegraphics[width=\columnwidth]{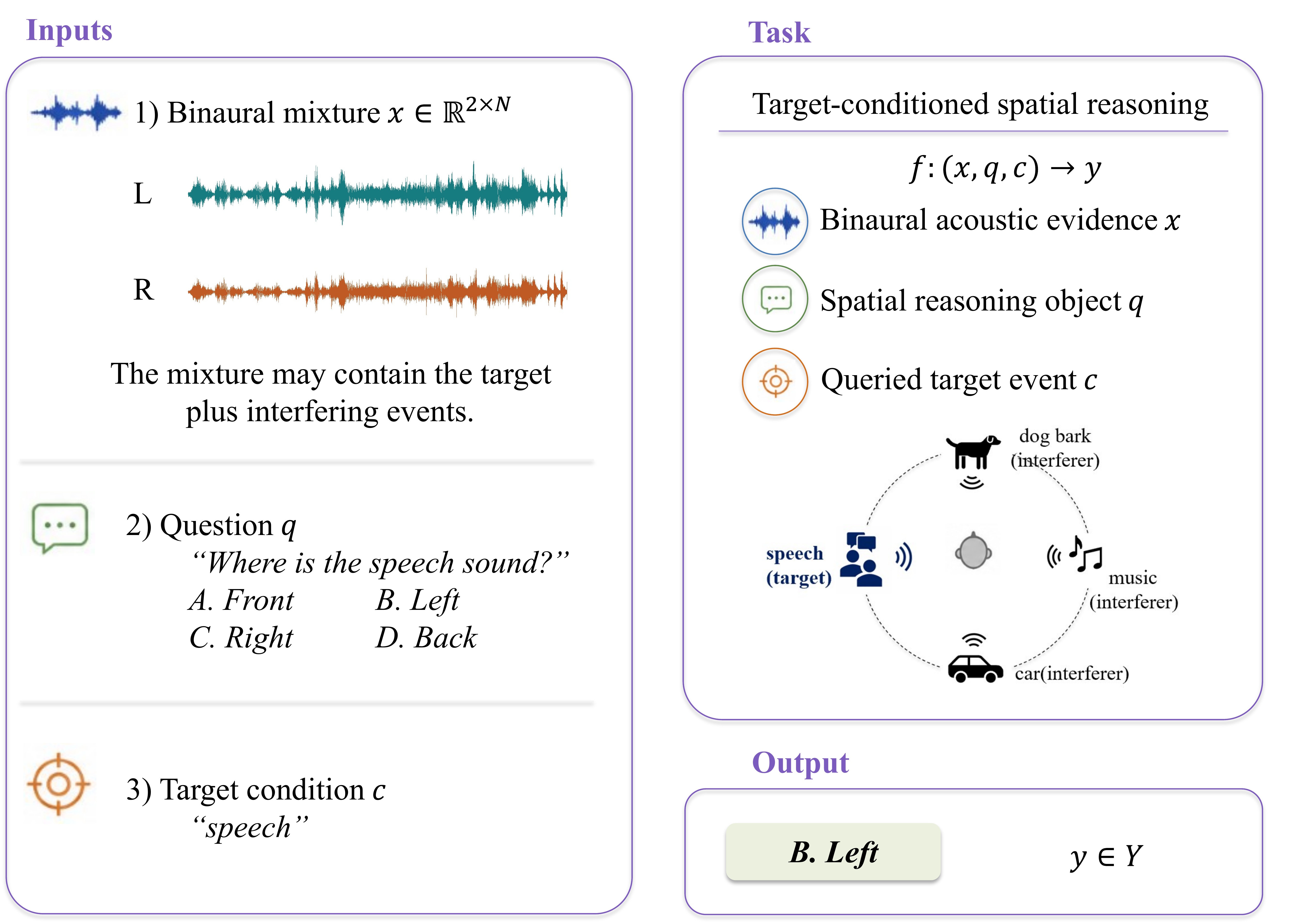}
    \caption{
    Task formulation of target-conditioned spatial audio reasoning in multi-event scenes.
    }
    \label{fig:task_formulation}
\end{figure}


\subsection{Task Formulation}


In Figure~\ref{fig:task_formulation}, we introduce the task formulation of target-conditioned spatial audio reasoning in multi-event scenes.
Each example consists of a binaural waveform \(\xb \in \R^{2\times N}\), a natural-language spatial question \(q\), and a target event condition \(c\). 
\(N\) denotes the number of audio samples per channel, while \(c\) is the event phrase specified by the question, such as the sound event whose location, distance, elevation, or motion is being queried. 
We treat \(c\) as an explicit input rather than asking the model to extract the target event from arbitrary free-form language. 
Importantly, \(c\) only specifies only the event identity, not its presence or spatial state.

The task is to predict an answer \(y \in \mathcal{Y}\), where \(\mathcal{Y}\) is the QA answer space:
\begin{equation}
f : (\xb, q, c) \mapsto y .
\end{equation}
Thus, the model must use the binaural acoustic evidence \(\xb\) and the reasoning objective in \(q\) to infer the spatial state of the event specified by \(c\), rather than reasoning over the acoustic scene as an unconstrained whole.

\begin{figure*}[t]
    \centering
    \includegraphics[
    width=0.8\textwidth
    ]{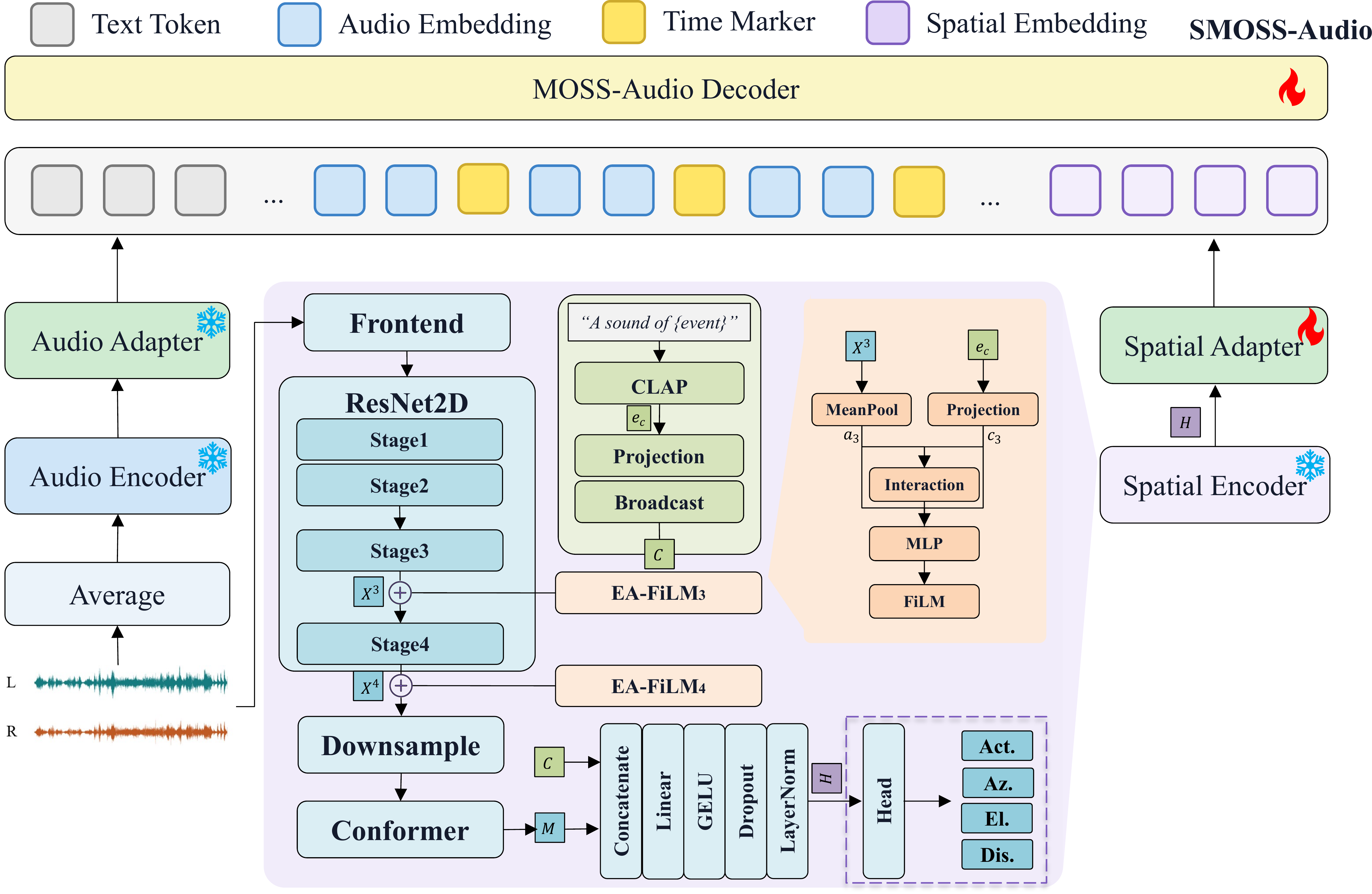}
    \caption{
    Model architecture of SMOSS-Audio.
    }
    \label{fig:system_pipeline}
\end{figure*}

\subsection{Event-Conditioned Spatial Encoder}

Given a binaural waveform
\(\xb\in\mathbb{R}^{2\times N}\) and a target-event condition \(c\),
the event-conditioned spatial encoder predicts the frame-level target activity and spatial state:
\begin{equation}
(\hat{\mathbf a},
 \hat{\mathbf z}^{\theta},
 \hat{\mathbf z}^{\phi},
 \hat{\mathbf z}^{d})
=
f_{\theta}(\xb,c).
\end{equation}
\(\hat{\mathbf a}\in\mathbb{R}^{T}\) contains target-activity logits, while
\(\hat{\mathbf z}^{\theta}\in\mathbb{R}^{T\times360}\),
\(\hat{\mathbf z}^{\phi}\in\mathbb{R}^{T\times180}\), and
\(\hat{\mathbf z}^{d}\in\mathbb{R}^{T\times21}\)
represent logits over discretized azimuth, elevation, and distance, respectively. The encoder must associate the target query with the corresponding source in a multi-event mixture and suppress spatial predictions when the queried event is absent.

\paragraph{Binaural scene encoding.}
The binaural waveform is converted by the spatial frontend into a five-channel time--frequency representation containing the left and right log-mel spectra, ILD, and the cosine and sine of IPD. The two spectral channels preserve event-related acoustic content, while ILD and IPD expose the binaural level and phase cues required for localization.

A four-stage ResNet2D progressively transforms these features into higher-level spectro-temporal and spatial representations. Stages 1 and 2 remain query-independent, allowing the network to learn generic acoustic and binaural patterns. Target conditioning is introduced only at Stages 3 and 4 through Evidence-Aware FiLM (EA-FiLM). For each conditioned stage, the stage output is modulated by the corresponding EA-FiLM block and the conditioned feature is passed to the next ResNet stage or to the downsampling module.

\paragraph{Evidence-Aware FiLM.}
EA-FiLM conditions high-level binaural features on both the queried event and the acoustic content of the current mixture. 
For each conditioned ResNet stage \(l\in\{3,4\}\), the target-event description is encoded as \(\ec\) by a frozen LAION-CLAP text encoder~\cite{wu2023clap} and projected into the stage channel space to obtain the query feature \(\mathbf c_l\).
The current stage output \(\mathbf X^{(l)}\) is mean-pooled over time and frequency to obtain an audio-evidence feature \(\mathbf a_l\), which summarizes the event--spatial patterns represented at that stage. Thus, \(\mathbf c_l\) specifies the source of interest, while \(\mathbf a_l\) provides acoustic context from the observed mixture.

EA-FiLM combines the query feature, audio evidence, and their element-wise interaction to generate channel-wise scale and shift parameters:
\begin{equation}
[\boldsymbol{\gamma}_l;\boldsymbol{\beta}_l]
=
g_l\!\left(
\mathbf c_l+\mathbf a_l+\mathbf c_l\odot\mathbf a_l
\right),
\qquad l\in\{3,4\},
\end{equation}
where the interaction term captures the compatibility between the queried event and the current acoustic representation. A stage-specific MLP \(g_l\)
maps the joint condition to FiLM parameters, which modulate the stage feature as
\begin{equation}
\widetilde{\mathbf X}^{(l)}
=
(1+\boldsymbol{\gamma}_l)\odot\mathbf X^{(l)}
+
\boldsymbol{\beta}_l.
\end{equation}

EA-FiLM derives its modulation from the target query and the observed audio, allowing the encoder to adapt its spatial representation to the queried event under different interference levels and presence conditions.
We apply EA-FiLM only after ResNet Stages 3 and 4, where higher-level event--spatial patterns emerge, while leaving earlier stages unconditioned to preserve generic low-level binaural cues.

\paragraph{Temporal encoding and frame-wise fusion.}
After Stage 4, the conditioned feature is frequency-pooled and temporally aligned with the supervision grid. A four-layer Conformer\cite{gulati2020conformer} models the target-aware sequence and produces the frame-level acoustic memory
\(\Mb=[\mathbf m_1,\ldots,\mathbf m_T]\in\mathbb{R}^{T\times D}\), capturing the temporal activity pattern and spatial motion of the queried source.

The CLAP embedding \(\ec\) is projected to the model dimension and broadcast across time as the frame-wise condition
\(\mathbf C=[\mathbf C_1,\ldots,\mathbf C_T]\in\mathbb{R}^{T\times D}\).
For each frame, the acoustic token and text condition are concatenated and fused as
\(\mathbf h_t=\operatorname{LN}(\operatorname{Dropout}(
\operatorname{GELU}(\mathbf W_h[\mathbf m_t;\mathbf C_t])))\).
The fused sequence
\(\mathbf H=[\mathbf h_1,\ldots,\mathbf h_T]\)
is fed to frame-wise heads for activity, azimuth, elevation, and distance prediction.

\paragraph{Multi-view present--absent training.}
For each binaural mixture with present events \(\mathcal{E}_{\mathrm{present}}=\{e_1,\ldots,e_K\}\), we create \(K+1\) query views: one positive view for each present event and one true absent-event view \((\xb,c=e_{\mathrm{abs}})\), where \(e_{\mathrm{abs}}\notin\mathcal{E}_{\mathrm{present}}\). For a present-event view \(c=e_i\), the activity and spatial labels are taken from event \(e_i\); for the absent-event view, the activity target is zero and spatial labels are ignored. The spatial encoder is trained with binary cross-entropy for activity detection and categorical cross-entropy for azimuth, elevation, and distance estimation. The activity loss is applied to all frames and teaches the encoder to detect whether the queried event is present. The spatial losses are applied only when the target is active and train the encoder to recover its frame-level location and motion. Together, these losses teach the encoder to switch between different queried sources in the same mixture and reject unsupported queries.

\paragraph{SMOSS-Audio integration.}
As illustrated in Figure~\ref{fig:system_pipeline}, SMOSS-Audio preserves the original MOSS-Audio pathway, including the Audio Encoder, Audio Adapter, text and audio embeddings, time markers, and decoder backbone, while adding an event-conditioned Spatial Encoder and an attention-based Spatial Adapter. The original Audio Encoder and Audio Adapter produce the MOSS-Audio audio embeddings. In parallel, the Spatial Encoder and Spatial Adapter produces the spatial embeddings.

In the proposed spatial pathway, the Spatial Adapter uses learned queries to attend to the target-conditioned sequence \(\mathbf H\), and a two-layer MLP projects the resulting representations into the hidden space of the MOSS-Audio Decoder. These spatial tokens replace dedicated \texttt{<EVENT\_SPATIAL>} placeholders in the decoder sequence alongside the original text and audio embeddings. Thus, SMOSS-Audio differs from MOSS-Audio mainly by adding a target-specific spatial stream while preserving the original audio-language pathway. During QA training, the Spatial Encoder remains frozen, and an autoregressive loss is applied only to the ground-truth answer tokens, which updates the Spatial Adapter and decoder LoRA parameters.

\section{TC-SpARQ Dataset}

We construct TC-SpARQ, a binaural QA benchmark for target-specific spatial reasoning in multi-event scenes. Each example contains a 10-second binaural mixture and a natural-language question that explicitly includes the target event. The answer depends only on the target's spatial state or motion, while all other events act as distractors.

\subsection{Dataset Construction Pipeline}

TC-SpARQ is constructed in three stages: source-pool construction, spatial scene construction, and target-conditioned QA generation.

\paragraph{Source-pool construction.}
We extract non-overlapping event segments of at least 3 seconds from AudioSet Strong~\cite{hershey2021benefit} and crop them into single-event source waveforms. Source recordings are partitioned before rendering to avoid source-level leakage. After validation, the training, development, and testing pools contain 38,448, 4,304, and 6,601 event recordings, respectively.

\paragraph{Spatial scene construction.}
Scenes are rendered independently by sampling from split-aligned event and binaural room impulse response (BRIR) pools.

Each scene contains one target and zero to three interferers, with mutually distinct target and interferer labels. 
All sources in a mixture are rendered within the same acoustic scene, sharing the same room, listener position, head-related transfer function (HRTF) subject, and reverberation condition; cross-scene rendering is not allowed. 
We use Pyroomacoustics~\cite{scheibler2018pyroomacoustics} to generate BRIRs at 32\,kHz for 10-second clips. 
Rooms are simulated as shoebox enclosures with sampled dimensions $L_x \times L_y \times L_z$, where $L_x,L_y\in[3,15]$\,m and $L_z\in[2.5,7.5]$\,m.
Each BRIR has 32,000 samples and is simulated with reflection order 10 under scalar absorption, where the absorption coefficients range from 0.2504 to 0.7500 and the resulting RT60 ranges from 0.1277\,s to 1.1126\,s. 
HRTFs are drawn from 104 ARI SOFA paths, using a listener geometry with 0.18\,m ear spacing and 1.5\,m listener height. 
Source positions cover azimuths in $[-180^\circ, 180^\circ)$, elevations in $[-45^\circ, 45^\circ]$, and distances from 0.5\,m to 10.0\,m. 
Static sources use fixed BRIRs, while dynamic sources follow time-varying BRIR trajectories with synchronized azimuth, elevation, and distance annotations at 10\,FPS, yielding 100 frames per clip. 
Dynamic trajectories cover horizontal, elevation, and depth motion, with slow, medium, and fast speed tiers containing 4,746, 3,773, and 1,481 trajectories, respectively. 
We split static BRIRs into 48k/6k/6k train/dev/test partitions and dynamic BRIR trajectories into 8k/1k/1k train/dev/test partitions.
HRTF subjects are shared across these partitions.

\begin{table}[t]
\centering
\begingroup
\small
\setlength{\tabcolsep}{3pt}
\begin{tabular}{lrrrcl}
\toprule
Split & \#Scenes & \#QA & \#Absent & Absent (\%) & Interferers \\
\midrule
Train        & 37,609 & 57,718 & 14,549 & 25.21 & 0, 1, 2 \\
Dev  &  3,583 &  4,792 &  1,209 & 25.23 & 0, 1, 2 \\
Test         &  3,504 &  4,687 &  1,183 & 25.24 & 0, 1, 2 \\
Test-3Intf   &  1,165 &  1,556 &    391 & 25.13 & 3       \\
\bottomrule
\end{tabular}
\endgroup
\caption{
TC-SpARQ split statistics.
}
\label{tab:tc_sparq_split_stats}
\end{table}

\paragraph{Target-conditioned QA generation.}
Questions are generated from the target source's spatial annotations. 
TC-SpARQ defines 12 QA types covering static spatial state and dynamic motion, including left--right, front--back, 4-way and 8-way direction, distance, elevation, motion detection, horizontal, depth, and elevation motion, and onset and offset locations.
Each type uses 15 manually reviewed templates, giving 180 canonical templates in total. Answers are presented in multi-choice format, with an additional ``not present in the audio'' option to support absent target queries. Absent-query examples reuse the same scenes from present-target questions but replace the queried event with an absent class and set answer to not-present.  Template usage and answer positions are balanced. Then the generated questions are paraphrased using GPT5.4-mini for language diversity.

TC-SpARQ contains three interference regimes: \emph{0-Intf}, \emph{1/2-Intf}, and a held-out \emph{3-Intf} split. The first two match the training interference range, whereas 3-Intf evaluates generalization beyond it. 
Table~\ref{tab:tc_sparq_split_stats} summarizes the final release. The dataset contains 57,718 training, 4,792 development, 4,687 test, and 1,556 held-out 3-Intf QA instances.

\section{Experiments}

\subsection{Spatial Encoder Pretraining Data}

The event-conditioned spatial encoder is pretrained on target-conditioned localization and tracking data before QA fine-tuning. We construct separate static and dynamic pretraining sets, each containing 38,448 training examples, 4,304 development examples, and 6,601 test examples. The data are generated by combining source events and BRIRs from matched train, development, and test partitions, and each rendered example provides frame-level supervision for target activity, azimuth, elevation, and distance.

\subsection{Baselines and Comparison Protocol}

We evaluate the spatial encoder independently of the QA system.
TQ-SEL~\cite{text-queried} predicts only target azimuth and assumes that the queried event is present.
Spatial-AST~\cite{bat} produces a clip-level spatial estimate and therefore does not directly support frame-wise dynamic trajectories, while neither Spatial-AST nor SELDnet~\cite{seld} natively accepts target-event text queries or handles absent queries.
For a task-aligned comparison, we construct task-tuned adaptations of all three baselines.
For TQ-SEL, frame-wise GCC-PHAT features are concatenated with the CLAP target-query embedding before a bidirectional LSTM.
For SELDnet and Spatial-AST, the query is fused after their query-independent audio backbones.
All adapted models use activity, azimuth, elevation, and distance heads, are trained with present and true absent queries, and use identical data splits and mixed 0/1/2-interferer evaluation.

We compare SMOSS-Audio with random guessing, general LALMs, task-tuned audio-language baselines, spatial-audio reasoning models, and a rule-based baseline.
For general LALMs without a native binaural spatial interface, we evaluate MOSS-Audio-4B-Instruct\cite{moss-audio}, Qwen2-Audio-7B-Instruct\cite{qwen2audio}, and MiDashengLM-7B\cite{dinkel2025midashenglm} by averaging the left and right channels into a monaural waveform. These non-spatial baselines test whether general audio understanding and language priors alone are sufficient for TC-SpARQ.
We additionally include \emph{MOSS-Audio + LoRA}, which is tuned on the TC-SpARQ QA data without the proposed spatial encoder.
\emph{BAT + tuning} is our task-tuned BAT baseline~\cite{bat}.
It uses a frozen, task-adapted Spatial-AST encoder, while its lightweight spatial-token adapter and the LoRA parameters of the BAT-initialized language model are fine-tuned on TC-SpARQ.
\emph{Encoder + Rules} uses the same frozen spatial encoder as SMOSS-Audio but maps its predictions to answers using the original QA rules. Static QA uses aggregated active-frame predictions, while dynamic QA uses the first and last active frames, with decoding parameters selected on Dev.

To diagnose whether models rely on spatial evidence rather than shortcut priors, we evaluate three controls. 
In Zero audio, the input waveform is replaced with zeros, testing whether the model depends on acoustic evidence. 
In Zero spatial, the spatial side-channel representation is zeroed while keeping the question and remaining model inputs available, testing the contribution of the spatial conditioning pathway. 
In Choice permutation, answer choices are permuted at evaluation time with corrected answer labels, testing robustness to answer-position shortcuts. 

All LALM-based models are evaluated using the same multiple-choice prompting
protocol and greedy decoding.
We parse an explicit option letter or an exact, unambiguous option text from
each generated response; outputs that cannot be parsed are counted as
incorrect.
For each individual QA type, accuracy is computed over all examples of that
task, including both present- and absent-target queries.
Aggregate Test, Test-3Intf, static, and dynamic scores are computed as the
unweighted mean of the corresponding task accuracies.
Unless otherwise stated, all results are reported as percentages.
All experiments are conducted with the same fixed random seed for reproducibility.

\subsection{Implementation Details}

\paragraph{Spatial encoder pretraining.}

The spatial encoder is trained for up to 60 epochs with a minimum of 20 epochs.
We use a base batch size of 24, AdamW optimization with learning rate \(1\times10^{-4}\), weight decay \(1\times10^{-4}\), warmup ratio 0.05.
The loss is a weighted sum of frame-wise activity, azimuth, elevation, and distance losses, with all four loss weights set to 1.0.
The positive class weight for activity is set to 2.0, and azimuth labels use circular smoothing with \(\sigma=2.0\).
After each epoch, we evaluate the model on the full static and dynamic development splits and select the best checkpoint by the average development selection score, using early stopping with patience 10 and minimum improvement 0.001.
The spatial encoder has 10.55M trainable parameters, including 0.46M parameters in the condition module.

\paragraph{SMOSS-Audio training.}

We integrate the trained spatial encoder into SMOSS-Audio with a lightweight event-spatial adapter.
The base audio-language model is MOSS-Audio-4B-Instruct.
During SMOSS-Audio training, the spatial encoder remains frozen.
For each question-answering example, we use the queried target event text as the condition.
Only the event-spatial adapter and LoRA parameters on the language-model self-attention \(q\)- and \(v\)-projection layers are updated.

We train SMOSS-Audio for three epochs with batch size 4, resulting in 43,289 optimization steps on a single NVIDIA A100-SXM4-80GB GPU.
Both the LoRA parameters and the event-spatial adapter use learning rate \(1\times10^{-4}\) with a linear schedule and 1,000 warmup steps.
The trainable parameter count is 7.61M, including 5.90M LoRA parameters and 1.71M event-spatial adapter parameters.
LoRA uses rank 16 and scaling factor 32.

\section{Results}
\label{sec:results}

\subsection{Spatial Encoder Performance and Ablation Study}

Activity Recall (ActR) measures the fraction of ground-truth active target frames predicted as active, while Absent-event False Positive Rate (AbsFPR) measures false activity predictions under truly absent-event queries. Under the E2E (Act.) group, we report three end-to-end metrics: Az10, El5, and D1. These metrics are evaluated on ground-truth active target frames and require both
correct activity detection and an azimuth, elevation, or distance error within \(10^\circ\), \(5^\circ\), or \(1\,\mathrm{m}\), respectively. Pair-Switch@10 (PS10) evaluates same-audio query--source binding: for two target-event queries associated with the same audio mixture, both queried views must be localized within \(10^\circ\) of their respective target azimuths. All metrics are reported as percentages.

Table~\ref{tab:spatial_baseline_comparison} shows that our encoder provides the strongest overall balance between target detection, end-to-end localization, and query--source binding under mixed 0/1/2-interferer conditions. It achieves the lowest AbsFPR (\(24.84\%\)), the highest Az10 (\(65.24\%\)) and El5 (\(51.59\%\)), and a substantially higher PS10 (\(42.89\%\)) than all baselines. Spatial-AST obtains a slightly higher D1 (\(66.77\%\) versus \(65.46\%\)), but exhibits a much larger AbsFPR and substantially weaker binding. Although all adapted baselines achieve higher ActR, their high false-positive rates show that activity recall alone does not indicate reliable rejection or target grounding.

Table~\ref{tab:encoder_ablation} shows that the text query is essential for selecting the intended source. Removing it reduces Az10 from \(65.24\%\) to \(56.45\%\) and PS10 from \(42.89\%\) to \(26.15\%\), while increasing AbsFPR to \(35.11\%\). Compared with query-only FiLM (w/o audio evidence), full EA-FiLM improves Az10, D1, and PS10, with a slight increase in AbsFPR. The parameter-free interaction yields smaller additional gains. Removing absent-event views raises ActR and all three end-to-end localization scores, but increases AbsFPR sharply from \(24.84\%\) to \(70.81\%\). Present-only training therefore favors frequent activity predictions, improving scores on active frames at the cost of unreliable absent-query rejection. The full model best balances detection, localization, and query--source binding.

\begin{table}[t]
\centering
\begingroup
\small
\setlength{\tabcolsep}{0pt}
\begin{tabular}{@{}lccc@{\hspace{3pt}}c@{\hspace{5pt}}c@{\hspace{5pt}}c@{}}
\toprule
& \multicolumn{2}{c}{Det.}
& \multicolumn{3}{c}{E2E (Act.)}
& \multicolumn{1}{c}{Bind.} \\
\cmidrule(lr){2-3}
\cmidrule(lr){4-6}
\cmidrule(lr){7-7}
Model
& ActR $\uparrow$
& AbsFPR $\downarrow$
& Az10 $\uparrow$
& El5 $\uparrow$
& D1 $\uparrow$
& PS10 $\uparrow$ \\
\midrule

Spatial-AST
& 88.87
& \underline{51.58}
& 46.83
& 44.48
& \textbf{66.77}
& 7.26 \\

SELDnet
& \underline{89.63}
& 53.84
& 26.94
& 40.35
& 57.70
& 2.91 \\

TQ-SEL
& \textbf{91.17}
& 64.44
& \underline{53.10}
& \underline{45.25}
& 63.68
& \underline{12.02} \\

\textbf{Ours}
& 83.99
& \textbf{24.84}
& \textbf{65.24}
& \textbf{51.59}
& \underline{65.46}
& \textbf{42.89} \\
\bottomrule
\end{tabular}
\endgroup
\caption{
Comparison of target-conditioned spatial encoders.
}
\label{tab:spatial_baseline_comparison}
\end{table}

\begin{table}[t]
\centering
\begingroup
\small
\setlength{\tabcolsep}{0pt}
\begin{tabular}{@{}lccc@{\hspace{3pt}}c@{\hspace{5pt}}c@{\hspace{5pt}}c@{}}
\toprule
& \multicolumn{2}{c}{Det.}
& \multicolumn{3}{c}{E2E (Act.)}
& \multicolumn{1}{c}{Bind.} \\
\cmidrule(lr){2-3}
\cmidrule(lr){4-6}
\cmidrule(lr){7-7}
Model
& ActR $\uparrow$
& AbsFPR $\downarrow$
& Az10 $\uparrow$
& El5 $\uparrow$
& D1 $\uparrow$
& PS10 $\uparrow$ \\
\midrule
\textbf{Ours}
& \underline{83.99}
& 24.84
& \underline{65.24}
& 51.59
& \underline{65.46}
& \textbf{42.89} \\

w/o audio evidence
& 82.75
& \textbf{22.95}
& 63.73
& 51.12
& 63.91
& 42.04 \\

w/o query
& 82.01
& 35.11
& 56.45
& 48.45
& 61.28
& 26.15 \\

w/o interaction
& 83.50
& \underline{24.60}
& 64.47
& \underline{51.68}
& 64.71
& \underline{42.73} \\

w/o AV
& \textbf{96.11}
& 70.81
& \textbf{72.65}
& \textbf{59.16}
& \textbf{74.30}
& 41.69 \\

\bottomrule
\end{tabular}
\endgroup
\caption{
Ablation study of the EA-FiLM conditioning signal and
absent-event view (AV) training strategy.
}
\label{tab:encoder_ablation}
\end{table}

\begin{table*}[t]
\centering
\begingroup
\small
\setlength{\tabcolsep}{2pt}
\begin{tabular*}{\textwidth}{@{\extracolsep{\fill}}lcccccc|cccccc|cc@{}}
\toprule
\multirow{2}{*}{Model}
& \multicolumn{6}{c|}{Test Static QA}
& \multicolumn{6}{c|}{Test Dynamic QA}
& \multicolumn{2}{c}{Test-3Intf} \\
\cmidrule(lr){2-7}
\cmidrule(lr){8-13}
\cmidrule(lr){14-15}
& LR
& FB
& Dir4
& Dir8
& Dist.
& Elev.
& Mot.
& H-Mot.
& D-Mot.
& E-Mot.
& Onset
& Offset
& Static
& Dynamic \\
\midrule

Random Guess 
& 33.33 & 33.33 & 20.00 & 11.11 & 25.00
& 25.00 & 33.33 & 25.00 & 25.00 & 25.00
& 20.00 & 20.00 & 24.63 & 24.72 \\

MOSS-Audio 
& 35.19 & 32.52 & 19.47 & 8.31 & 29.50
& 23.18 & 34.52 & 22.00 & 24.49 & 24.25
& 18.93 & 19.20 & 21.40 & 24.60 \\

Qwen2-Audio
& 34.30 & 38.08 & 21.87 & 10.68 & 29.75 & 27.08
& 34.30 & 26.00 & 22.45 & 26.50 & 17.07 & 18.93
& 25.06 & 23.19 \\

MiDashengLM
& 34.74 & 35.63 & 21.87 & 12.46 & 26.50 & 23.70
& 35.41 & 22.25 & 23.13 & 24.00 & 21.33 & 20.00
& 25.04 & 25.15 \\




MOSS-Audio + LoRA
& 60.80 & 56.57 & 37.60 & 24.93 & 46.25 & 45.57
& 59.24 & 43.50 & 44.56 & 45.50 & 37.60 & 33.87
& 42.96 & 42.52 \\

BAT + tuning
& 75.95 & 59.24 & 62.93 & 51.63 & \underline{62.75} & 54.95
& \underline{73.05} & 55.00 & 46.94 & 55.50 & 70.13 & 70.67
& \underline{52.00} & \underline{55.29} \\

Encoder + Rules
& \underline{81.51} & \underline{74.83} & \underline{73.87} & \underline{71.22} & 57.00 & \underline{61.98}
& 66.59 & \textbf{75.75} & \underline{70.41} & \textbf{62.50} & \underline{77.33} & \underline{74.67}
& 51.12 & 54.78 \\

SMOSS-Audio
& \textbf{89.98} & \textbf{78.84} & \textbf{77.33} & \textbf{77.15} & \textbf{73.00} & \textbf{76.82}
& \textbf{83.96} & \underline{64.25} & \textbf{81.97} & \underline{61.75} & \textbf{80.80} & \textbf{80.27}
& \textbf{64.70} & \textbf{62.77} \\

\bottomrule
\end{tabular*}
\endgroup
\caption{
Main comparison on TC-SpARQ.
}
\label{tab:main_comparison_prior_aware}
\end{table*}

\begin{table}[t]
\centering
\begingroup
\small
\setlength{\tabcolsep}{1pt}
\begin{tabular}{@{}llcccc@{}}
\toprule
Model
& Split
& Real
& \shortstack{Zero\\audio}
& \shortstack{Zero\\spatial}
& \shortstack{Choice\\perm.} \\
\midrule

\multirow{2}{*}{MOSS-Audio + LoRA}
& Test       & 44.67 & 39.48 & --    & 44.95 \\
& Test-3Intf & 42.74 & 39.53 & --    & 42.06 \\
\midrule

\multirow{2}{*}{BAT + tuning}
& Test       & \underline{61.56} & 39.37 & 35.35 & 61.68 \\
& Test-3Intf & \underline{53.64} & 38.01 & 35.09 & 53.80 \\
\midrule

\multirow{2}{*}{SMOSS-Audio}
& Test       & \textbf{77.18} & 37.32 & 46.77 & 77.47 \\
& Test-3Intf & \textbf{63.74} & 36.24 & 43.74 & 64.21 \\

\bottomrule
\end{tabular}
\endgroup
\caption{Control-based diagnosis on TC-SpARQ.}
\label{tab:controls_prior_diagnosis}
\end{table}

\begin{table}[t]
\centering
\begingroup
\small
\setlength{\tabcolsep}{3pt}
\begin{tabular}{@{}llccc@{}}
\toprule
Model
& Split
& \shortstack{Present\\acc.}
& \shortstack{Absent\\acc.}
& \shortstack{Present\\FNR} \\
\midrule

\multirow{2}{*}{MOSS-Audio + LoRA}
& Test & 30.66 & \textbf{89.35} & \underline{8.11} \\
& Test-3Intf & 28.59 & \textbf{88.24} & \underline{16.05} \\
\midrule

\multirow{2}{*}{BAT + tuning}
& Test & \underline{62.77} & 78.28 & 12.93 \\
& Test-3Intf & \underline{48.40} & 81.33 & 16.48 \\
\midrule

\multirow{2}{*}{SMOSS-Audio}
& Test & \textbf{74.45} & \underline{85.80} & \textbf{5.94} \\
& Test-3Intf & \textbf{57.56} & \underline{83.12} & \textbf{12.36} \\

\bottomrule
\end{tabular}
\endgroup
\caption{
Present/absent diagnostics on TC-SpARQ.
}
\label{tab:present_absent_model_comparison}
\end{table}

\begin{table}[t]
\centering
\begingroup
\small
\setlength{\tabcolsep}{1pt}
\begin{tabular}{@{}lcccc@{}}
\toprule
Model
& Real
& \shortstack{Zero\\audio}
& \shortstack{Zero\\spatial}
& \shortstack{Choice\\perm.} \\
\midrule
MOSS-Audio + LoRA
& 36.00 & 34.17 & -- & 31.92 \\

BAT + tuning
& \underline{58.92} & 32.58 & 34.58 & 58.33 \\

SMOSS-Audio
& \textbf{68.67} & 33.58 & 34.08 & 68.42 \\
\bottomrule
\end{tabular}
\endgroup
\caption{
External ESC-50 unseen-event diagnostic.
}
\label{tab:esc50_unseen_model_comparison}
\end{table}

\subsection{Main Results on TC-SpARQ}

Table~\ref{tab:main_comparison_prior_aware} reports the main QA results on
TC-SpARQ.
The zero-shot audio-language models remain close to random guessing across
most spatial QA types, indicating that general audio understanding alone does
not provide reliable target-specific spatial reasoning.
MOSS-Audio + LoRA improves substantially over the original MOSS-Audio,
showing that QA fine-tuning helps the model learn the task format and dataset
regularities.
Nevertheless, its performance remains limited on fine-grained spatial tasks,
particularly 8-way direction and dynamic localization.

BAT + tuning substantially outperforms MOSS-Audio + LoRA.
SMOSS-Audio improves accuracy over BAT + tuning by
25.52, 21.87, and 35.03 percentage points on 8-way direction,
elevation, and depth motion, respectively.
Under Test-3Intf, SMOSS-Audio achieves 64.70\% static and
62.77\% dynamic macro accuracy, demonstrating more robust
target-specific spatial reasoning.
Compared with Encoder + Rules, SMOSS-Audio improves macro QA
accuracy by 6.54 and 10.79 percentage points on Test and
Test-3Intf, respectively.
Encoder + Rules performs better on horizontal and elevation
motion on Test. These gains reflect system-level differences
rather than the isolated contribution of the LLM decoder.

\subsection{Control Analysis and Shortcut Diagnosis}
Table~\ref{tab:controls_prior_diagnosis} examines whether the gains arise from acoustic and spatial evidence rather than dataset or answer-position priors.
For MOSS-Audio + LoRA, zeroing the audio reduces accuracy only from 44.67\% to 39.48\% on Test and from 42.74\% to 39.53\% on Test-3Intf.
This small drop suggests that much of its improvement comes from the QA format and dataset regularities rather than reliable spatial evidence.

BAT + tuning exhibits greater input dependence.
Its Test accuracy decreases from 61.56\% to 39.37\% with zero audio and
to 35.35\% with zero spatial features.
On Test-3Intf, accuracy decreases from 53.64\% to 38.01\% and 35.09\%,
respectively.
Thus, BAT benefits from both the acoustic input and its adapted spatial
encoder, although its real-input performance remains below SMOSS-Audio.

SMOSS-Audio shows the strongest dependence on audio-spatial evidence.
Zero audio reduces its accuracy from 77.18\% to 37.32\% on Test and from
63.74\% to 36.24\% on Test-3Intf.
Removing the spatial representation reduces performance to 46.77\% and
43.74\%, close to MOSS-Audio + LoRA with real input.
This indicates that the event-conditioned spatial pathway accounts for
most of SMOSS-Audio's improvement over QA-only fine-tuning.
Choice permutation leaves all three models essentially unchanged, indicating
no dependence on fixed answer positions.

Table~\ref{tab:present_absent_model_comparison} further separates spatial
reasoning for present targets from absent-target rejection.
Present accuracy is the task-macro QA accuracy over present-target examples,
absent accuracy is the accuracy over absent-target queries, and present-FNR
is the fraction of present-target examples incorrectly predicted as absent.
MOSS-Audio + LoRA achieves high absent-only accuracy but only 30.66\%
present accuracy on Test and 28.59\% on Test-3Intf.
Its aggregate performance therefore does not translate into reliable
spatial reasoning when the queried event is present.

BAT + tuning improves present-target accuracy to 62.77\% on Test and
48.40\% on Test-3Intf, confirming that its spatial encoder provides useful
target-relevant information.
SMOSS-Audio achieves the most balanced behavior, with 74.45\% present and
85.80\% absent accuracy on Test.
Under three-interferer mixtures, it retains 57.56\% present and 83.12\%
absent accuracy, while its present-FNR rises from 5.94\% to 12.36\%.
Dense interference therefore increases missed-target errors and reduces
present-target reasoning accuracy, but the model does not collapse into
systematically predicting that the target is absent.

\subsection{External Unseen-Event Diagnostic}

To evaluate generalization to unseen event categories, we construct an external ESC-50 diagnostic with 16 manually verified classes absent from TC-SpARQ training labels. It contains 1,200 
QA examples balanced across 12 QA types and 0/1/2-interferer conditions.
Recordings are rendered using the TC-SpARQ test BRIR and trajectory pools.

As shown in Table~\ref{tab:esc50_unseen_model_comparison}, MOSS-Audio + LoRA
achieves 36.00\%, close to its zero-audio result of 34.17\%, indicating that
QA fine-tuning alone provides limited spatial transfer.
BAT + tuning performs substantially better at 58.92\%, but drops to 32.58\%
with zero audio and 34.58\% with zero spatial features.
Choice permutation preserves 58.33\% accuracy, showing that BAT uses
transferable audio-spatial evidence rather than fixed answer positions.

SMOSS-Audio performs best at 68.67\%, exceeding BAT + tuning by 9.75
percentage points.
Removing its audio or spatial representation reduces accuracy to 33.58\% and
34.08\%, respectively, whereas choice permutation preserves 68.42\%.
These results show that SMOSS-Audio transfers target-conditioned spatial
reasoning to unseen event categories through audio-spatial evidence rather
than memorized labels or answer-position shortcuts.

\section{Conclusion}

We introduced TC-SpARQ, a binaural benchmark for target-conditioned spatial reasoning in multi-event scenes, and SMOSS-Audio, which equips a LALM with event-conditioned spatial representations. SMOSS-Audio outperforms general and task-tuned baselines on static and dynamic spatial QA, including held-out three-interferer mixtures and unseen event categories. Ablations and controls show that the gains arise from target-specific audio-spatial evidence rather than shortcut priors, supporting target-conditioned spatial encoding for reasoning under interference.

\bibliography{aaai2027}

\end{document}